\documentclass{article}
\usepackage{arxiv}
\usepackage[utf8]{inputenc}
\usepackage[T1]{fontenc}
\usepackage{newtxtext,newtxmath}
\usepackage{amsmath}
\usepackage{microtype}
\usepackage{graphicx}
\usepackage{xcolor}
\usepackage{booktabs,array,tabularx,calc}
\usepackage{caption}
\usepackage{placeins}
\usepackage{needspace}
\usepackage{etoolbox}
\usepackage{xurl}
\usepackage[numbers,square]{natbib}
\usepackage[unicode,colorlinks=true,linkcolor=black,citecolor=black,urlcolor=black]{hyperref}
\usepackage{bookmark}
\definecolor{keyink}{HTML}{503663}
\newcommand{\keyvalue}[1]{\textbf{\textcolor{keyink}{#1}}}
\renewcommand{\shorttitle}{Repeated Pairing in Online Forums}
\renewcommand{\headeright}{Preprint}
\renewcommand{\undertitle}{Preprint}
\date{}
\renewcommand{\arraystretch}{1.22}

\makeatletter
\pretocmd{\@maketitle}{\renewcommand{\arraystretch}{1}}{}{}
\patchcmd{\@maketitle}{\rule{\z@}{24\p@}\@author}{\rule{\z@}{15\p@}\@author}{}{}
\patchcmd{\@maketitle}{\vskip 0.4in \@minus 0.1in \center{\@date}   \vskip 0.2in}{\vskip 0.08in}{}{}
\makeatother

\newcommand{\startappendix}{%
  \appendix
  \setcounter{table}{0}\renewcommand{\thetable}{A\arabic{table}}%
  \renewcommand{\theHtable}{app.\arabic{table}}%
  \setcounter{equation}{0}\renewcommand{\theequation}{A\arabic{equation}}%
  \renewcommand{\theHequation}{app.\arabic{equation}}%
}

\title{When Are Repeated Pairings in Reddit Posts Inevitable?}
\author{Pengjia Cui\\[1pt]\normalfont Computational Social Science, School of Social Sciences\\\normalfont University of California San Diego\\[1pt]\normalfont\small\href{mailto:pcui@ucsd.edu}{pcui@ucsd.edu}\quad\textbar\quad\href{https://orcid.org/0009-0004-6360-8897}{ORCID 0009-0004-6360-8897}}
\hypersetup{pdftitle={When Are Repeated Pairings in Reddit Posts Inevitable?},pdfauthor={Pengjia Cui},pdfsubject={Repeated pairing in online forums},pdfkeywords={online communities, hyperlinks, co-linking, temporal networks, repeated interaction}}
\begin{document}
\maketitle
\begin{abstract}
Which repeated pairings could a forum have avoided by grouping its links differently? We followed 7,202 cases in which a Reddit post linked to exactly two communities in its body (2014--2017). In 269 cases the same forum linked to both in one post again the next quarter. Fixing the number of destinations per post and each destination's total frequency made 59 pairings unavoidable in both quarters. Adding one count per destination, the number of times it appeared alone, raised that figure to 142, a majority. Keeping frequencies by exact list length raised it to 165. Only 36 repeats allowed alternatives at both dates. In an exploratory analysis, 16 of the 35 repeats with a full preceding quarter involved a prior body link between the communities. Those 16 exceeded the 95\% reference range of 7 to 13 given the initial pairs and later counts of pairs with and without prior links. Excluding one influential forum left ten, within the range of six to eleven. The ten also fell within range when we matched just the later total.
\end{abstract}

\section{Two games in the same post}

\begin{figure}[!t]
\centering
\includegraphics[width=\linewidth]{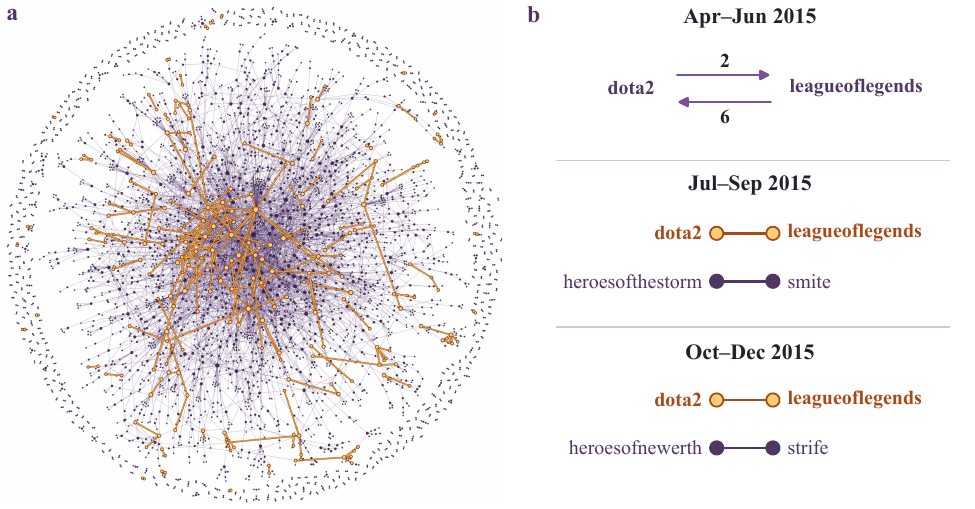}
\caption{\textbf{A repeated pair in a network of references.} \textbf{a} Each point is a destination community. Lines join the 5,310 distinct pairs that appeared as the only two destinations in a post. Gold marks the 182 pairs that shared another post in the next quarter in at least one of their original forums. A pair occupies one line across all forums and dates. \textbf{b} Arrows count earlier posts linking directly between the two gaming communities. The lines below show all two-destination posts in r/dotamasterrace in the next two quarters. This example was chosen to illustrate a return with alternatives.}
\label{fig:network}
\end{figure}

In the second half of 2015, one gaming forum linked to the communities for \emph{Dota 2} and \emph{League of Legends} in the same post twice, once per quarter. Only two other posts in that forum linked to more than one community. Each paired two different games (Figure~\ref{fig:network}b).

From July through September, 18 posts linked to the \emph{Dota 2} community and 17 to \emph{League of Legends}. From October through December the counts were 13 and 11. Yet each game appeared with another destination only once per quarter. Each time, four names filled two lists of two. Of the three ways to pair the names, just one kept the games together.

Now take away the other two lists. Suppose the forum still links to the other games, but only in posts with a single destination. Swapping one of those links into the two-game post would separate the original pair. It would also turn a game that always appeared alone into one with a companion. If we preserve that distinction, the pair has to recur.

The distinction changes which kind of repeat is most common. Across 3,221 Reddit forums we followed 7,202 cases in which a post linked to exactly two communities. In 808 cases the forum linked to both again the next quarter. In 539 the links always appeared in separate posts. In the other 269 the communities shared a post again.

We tried to break each pairing at each date, keeping the number of destinations in every post and the frequency of each destination in that forum and quarter. In 59 cases neither pairing could be broken. Adding one count per destination---how often it appeared alone---raised the number to 142. Keeping counts at every list length raised it to 165. The first extra count alone made a majority of the repeats unavoidable.

Only 36 repeats allowed other partners at both dates. The games were among them. In the preceding quarter, two posts in the \emph{Dota 2} community linked to \emph{League of Legends} and six went the other way. How much does the identity of the returning pair tell us once we know how many pairs had an earlier connection?

\section{What does a repeated pairing add?}

\subsection{A link between two places and a list that names them both}

Which destinations appear alongside a link is part of its context. Research on web links has long distinguished a recorded connection from the relationship that led someone to make it \cite{park2003}. On Reddit, links to posts in other communities have been studied as occasions for conflict and mobilization \cite{kumar2018}. Direct references to subreddits can also recommend a forum, make a joke or call attention to a community still to be formed \cite{krohn2022}. A post can bring two places into view for any of these reasons.

Counting incoming links reveals patterns of reliance among news outlets and concentration of attention to news sources \cite{pak2020,hagar2022}. Co-citation analysis asks which two works a third work cites together \cite{small1973}. On the web, most pairs of Canadian universities linked together in the pages examined by Vaughan and colleagues had an academic connection \cite{vaughan2007}. In scholarly publishing, a direct citation between two papers is more common among more frequently co-cited pairs \cite{dev2020}.

The Reddit record lets us observe both relations over time. One community \(A\) links to another \(B\). A third forum \(S\) links to both in a single post. Keeping \(S\) fixed lets us ask whether that forum puts \(A\) and \(B\) together again. This connects the presentation of published content to relations among participants in a networked public sphere \cite{friemel2023}.

Figure~\ref{fig:network}a shows the 3,984 destinations in the full network of initial pairs. The ForceAtlas2 layout \cite{jacomy2014} places each community once and collapses identical pairs across forums and dates. Of its 5,310 pairs, 589 had at least one follow-up in which the original forum linked to both destinations. Just 182 of those pairs appear in gold. A line can represent several occasions. Following each occasion separately gives a different account of recurrence from counting each visible line once.

\subsection{Repetition and the opportunity to choose another partner}

A forum could link to a popular community every week in a post devoted to it alone. That community would often be visible and never have a partner. A count of incoming links cannot distinguish this history from an equal number of appearances on lists of several communities.

Research on higher-order networks already counts the recurrence of a group inside larger interactions. Choo and Shin measure persistence by the number of time intervals in which the group appears \cite{choo2022}. Other studies ask how subsets forecast larger groups and how timing and memory vary with group size \cite{benson2018,iacopini2024,gallo2024}. In our setting a joint post containing a third destination preserves a pairing while changing the complete list. We track both outcomes.

Relational event models distinguish repetition by one sender from repetition elsewhere \cite{bianchi2024}. In email data, Lerner and Lomi found that both a sender's earlier use of the same receiver subset and past interaction among the receivers favored their joint selection \cite{lerner2023}. A related citation study found that papers tended to cite a work together with its references \cite{lernercitation2025}. Models of temporal hypergraphs also use the history of smaller groups to assess the recurrence of larger ones \cite{lernertemporal2025}.

Here we ask which individual repeats could have disappeared while preserving how often each destination appeared on each kind of list. This separates a logical implication of the records from a probability assigned to other feasible groupings. For pairs that could change, we then distinguish the number of candidate pairs a forum presents, the number with a prior link, and the identities of the pairs that return.

\section{Following a pair from one quarter to the next}

\subsection{The record and the starting pair}

We used the body-link file of the Stanford SNAP Reddit hyperlink network \cite{kumar2018}. Each row identifies a post in one subreddit and a link to a post in another. We call the publishing subreddit the source forum. We combine rows with the same source and post identifier, counting each distinct destination subreddit once. Thus a list of size two is a post with body links to two different destination communities. Its text may contain several links to each. The list records neither the order of those links nor the number of readers who followed them.

The body file has 286,561 rows and 259,092 posts. Of these, 12,542 have multiple destinations and 8,927 have exactly two. We use the recorded timestamps, from 31 December 2013 through 30 April 2017. Twelve quarters starting in 2014--2016 have a complete next quarter in the release. Our main analysis uses body links for every window. We also rebuild all windows after adding the separate title file, which shares no post identifiers with the body file.

A case begins when a source links to exactly two destinations \(A\) and \(B\) in one post. If that same pair constitutes the whole list several times in the quarter, we count the case once. The 7,720 qualifying posts give 7,202 cases in 5,169 source-quarters. A repeated pair can start a new case in a later quarter. We chose this starting rule to give every case one unambiguous pair, even when the same destinations also occurred on larger lists. It avoids letting a single long list create hundreds of starting pairs.

In the next quarter we look for \(A\) and \(B\) in the same source. A \emph{return} requires at least one post with both, whatever else appears in it. An exact return requires a post naming just those two. A source with no subsequent body-link posts stays in the original denominator. No source had to remain active to qualify.

\subsection{Making room for another partner}

We ask what a forum could change within a quarter while keeping the number of destinations in each post and each destination's total appearances. These are the degrees of the two types of nodes in a bipartite network of posts and destinations \cite{neal2021,cimini2022,ramirez2026}. What the comparison tells us depends on which additional features of the events it retains \cite{gauvin2022,preti2024}.

We first separate single-destination posts from all others. A community named alone ten times and on two longer lists must retain both counts. Next we also distinguish two-place lists from longer ones. Finally, our \emph{size-specific} comparison keeps each destination's count at every exact list length. At each step posts have labels, destinations cannot repeat within a post, and several posts may have identical lists.

A pairing is \emph{required} if every feasible assignment produces it and \emph{ruled out} if none does. It is \emph{open} if it can occur or fail to occur. At the start we test whether the two names must form a complete two-place list. Later we test whether they must share any post. We apply each test to one pair at a time. A pair can be required even though the forum could have published different kinds of lists.

Consider three two-place posts. If \(A\) and \(B\) each appear twice, they must overlap at least once. If they each appear once and a third destination occupies one place in all three posts, they cannot overlap. Even matching list sizes leave room for a third destination to determine which pairs can form. Appendix~\ref{app:bounds} derives the exact bounds from the Gale--Ryser criterion \cite{gale1957,ryser1957}, including this constraint from the other destinations.

Only after establishing what can change do we assign probabilities. We give all feasible assignments in a forum, quarter and exact list size equal weight. In the gaming example, two of six assignments to the two labeled posts put the focal games together. Their many appearances alone leave that probability of \(1/3\) unchanged.

We count assignments exactly for each pair \cite{miller2013}. Adding probabilities gives the expected count even for pairs competing for the same posts. Whole assignments give central 95\% reference ranges. Separately, we resample source forums 9,999 times to assess sensitivity to their relative weight (Appendix~\ref{app:both}).

\subsection{Looking back before either pairing}

A forum could have alternative partners in the later quarter yet have only one possible pairing in the first. To examine both dates, we begin again with all destinations used on two-place lists in the first quarter and mentioned in any post in the next. For every two of these destinations, we ask whether an initial two-place pairing is feasible. We include feasible pairs even if the forum never put them together. This supplies a comparison set for the pairs we observed.

We retain pairs for which the initial two-place pairing and the later joint post can each occur or fail to occur under the size-specific counts. Each of these \emph{candidates} can appear in both quarters, either one, or neither. In this comparison we redraw both periods. The initial pair can now change, which is why its denominator differs from the forward count of actual starts. We use the same reassigned posts whenever a quarter enters adjacent comparisons.

For a comparison of earlier ties we require a full quarter before the start. A \emph{prior link} means that at least one body link went from \(A\) to \(B\) or from \(B\) to \(A\) during that quarter. Either direction suffices. We use this same classification for both subsequent dates. Reassigning posts while preserving each forum's destination counts leaves these direct links present.

The analysis is exploratory. Earlier work in this archive examined within-quarter repetition (Appendix~\ref{app:origin}). We next followed observed pairs forward, then allowed both dates to vary. Inspection of recurring cases suggested the prior-link comparison. The comparisons across list lengths at both dates, the title-file check and the test holding only the later candidate count fixed followed inspection of the initial results.

\section{What happens to the original pair?}

\subsection{Most pairs lose at least one destination}

A forum put the same two destinations together in the next quarter in 269 of 7,202 cases (3.74\%). In 4,425 cases it mentioned neither destination again, including 1,674 with no later body-link activity at all. In 1,969 it mentioned just one (Table~\ref{tab:paths}).

\begin{table}[!htbp]
\centering
\caption{\textbf{Where the two destinations appeared next.} Each source, starting quarter and distinct two-destination set contributes one case. The lower three rows divide the 269 returns by the complete membership of the later posts.}
\label{tab:paths}
\begin{tabularx}{\linewidth}{@{}Xrrr@{}}
\toprule
Next-quarter record & Cases & \% of 7,202 & \% of 808\\
\midrule
Neither destination & 4,425 & 61.44 & ---\\
One destination & 1,969 & 27.34 & ---\\
Both, always in separate posts & 539 & 7.48 & 66.71\\
\keyvalue{At least one joint post} & \keyvalue{269} & \keyvalue{3.74} & \keyvalue{33.29}\\
\quad Only as the exact two-destination set & 148 & 2.05 & 18.32\\
\quad Only inside larger lists & 88 & 1.22 & 10.89\\
\quad In both forms & 33 & 0.46 & 4.08\\
\bottomrule
\end{tabularx}
\end{table}

Both destinations reappeared in 808 cases from 328 forums. Counting only the continued presence of both would include 539 cases in which they always appeared apart. Requiring a second list of exactly the same two destinations would miss 88 of the 269 returns. In those 88, every later post that paired the two also linked elsewhere.

\subsection{When could the later post have been different?}

\begin{figure}[!htbp]
\centering
\includegraphics[width=\linewidth]{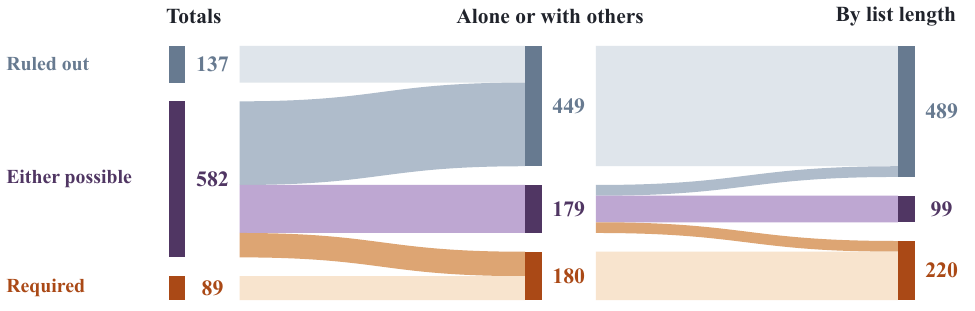}
\caption{\textbf{How many later pairings can change?} The bands track 808 cases with both destinations present again. Each column retains post lengths and progressively more detail about each destination's frequency. The middle column separates posts with one destination from those with several. Band widths count cases. The first quarter stays as observed.}
\label{fig:flows}
\end{figure}

We first keep the initial post as observed. Among the 808 cases, fixing later post lengths and total frequencies left 582 in which either outcome was possible. Separating appearances alone from appearances in company reduced that count to 179. Keeping each frequency by exact list length left 99 (Figure~\ref{fig:flows}).

Among the 539 pairs that stayed apart, 448 had at least one destination that appeared only alone. In another 39 the two shared no list length. In two more, the other destinations filled too many places for the pair to meet. None of these 489 pairs could have met under the size-specific comparison.

Of the 269 returns, 220 were required in the later quarter. In 66 the source had only one multi-destination post. In another 61 it published several lists, but the pair shared the only post of a particular length. In the remaining 93 their frequencies required an overlap even among several posts of the same length.

In the 99 open cases from 40 forums, 49 pairs returned against 29.70 expected. The difference of 19.30 returns amounts to 19.49 percentage points among the 99, or 2.39 points among all 808. The other 709 cases contribute zero to the difference because their outcomes are fixed. The 95\% source-resampling interval among the 808 is 0.74 to 4.42 points.

\subsection{Which destination could appear on its own?}

Two destinations can recur together in quite different ways. Every subsequent mention of either game might come in a post about both. One game might appear in many posts while the other appears only alongside it. Or the forum might mention each game separately and still bring the two together. The example in Figure~\ref{fig:network}b takes the third route.

\begin{figure}[!htbp]
\centering
\includegraphics[width=\linewidth]{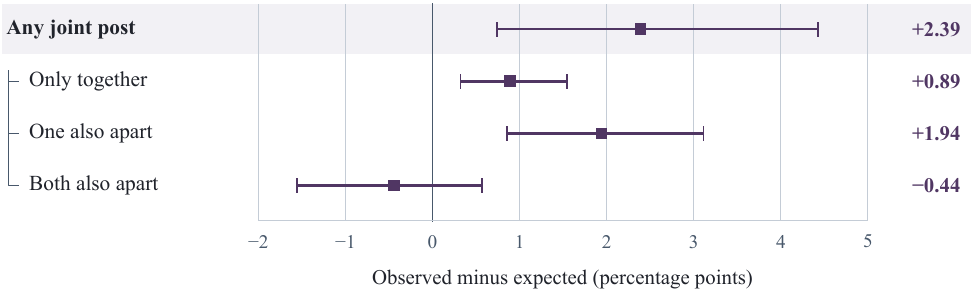}
\caption{\textbf{The three ways a pair can return.} Whiskers give percentile intervals from 9,999 resamples of the 328 source forums. Each square shows the observed share minus the size-specific expectation among all 808 cases. A separate appearance may include other destinations. We classify each outcome anew under each grouping. The three contributions sum to the first row before rounding.}
\label{fig:apart}
\end{figure}

Across all 808 follow-ups, we counted each of these outcomes in the observed posts and in their feasible alternatives. In 63 cases the two destinations appeared exclusively together, against 55.79 expected. In 115, just one also appeared without its partner, against 99.33 expected. In 91, each appeared without the other as well as jointly, against 94.59 expected (Figure~\ref{fig:apart}). Thus the excess was concentrated in returns where at least one destination appeared only in the other's company.

One mention is enough to produce apparent exclusivity. A destination that appears once and happens to share its post with the other member of the pair has no separate appearance by construction. We therefore counted the cases where each destination appeared at least twice. In those 360 cases the forum brought the pair together 158 times, against 154.12 expected. The difference of 1.08 points has an interval from $-0.85$ to $2.92$. In the other 448 cases, one or both destinations appeared just once. They account for 15.42 of the 19.30 excess returns. A rare destination's single appearance carries most of the aggregate difference.

\section{What the same 269 repeats tell us under different constraints}

\subsection{The distinction between appearing alone and appearing with others}

We now allow the first quarter to change too. At both dates we start with the least restrictive comparison and progressively narrow the possible assignments. Each row of Table~\ref{tab:two} follows the same 269 observed returns. Under the first comparison, 164 could have been broken at either date and just 59 were required at both. Separating single-destination from multi-destination appearances reverses that balance. The number required at both dates more than doubles, to 142.

\begin{table}[!htbp]
\centering
\caption{\textbf{When is a repeated pairing unavoidable?} Each row classifies the same 269 returns. We keep the number of destinations in every post and count each destination's appearances within the indicated groups of posts, separately for each forum and quarter. A pairing is required at the start if it must form a two-place list, and later if it must share any post.}
\label{tab:two}
\begin{tabularx}{\linewidth}{@{}Xrrrr@{}}
\toprule
& \multicolumn{3}{c}{Pairing required} & \\
\cmidrule(lr){2-4}
Frequencies kept by & Both dates & First only & Later only & Open at both\\
\midrule
All posts together & \keyvalue{59} & 16 & 30 & 164\\
One versus several destinations & \keyvalue{142} & 16 & 38 & 73\\
One, two, three or more & 163 & 15 & 33 & 58\\
Each exact list length & \keyvalue{165} & 13 & 55 & \keyvalue{36}\\
\bottomrule
\end{tabularx}
\end{table}

Distinguishing lists of two from longer lists raises 142 to 163. Distinguishing every remaining length adds just two more. The counts describe the constraints on a particular pairing. A forum may still choose how often to present each community alone or with others.

\subsection{What would we expect among pairs that could change twice?}

The 36 repeats with alternatives at both dates came from 19 forums. Among 664 candidates from 35 forums, 78 shared an initial two-place post. Of those, 36 returned and 42 did not. Another 115 candidates met only the later criterion and 471 met neither.

\begin{figure}[!htbp]
\centering
\includegraphics[width=\linewidth]{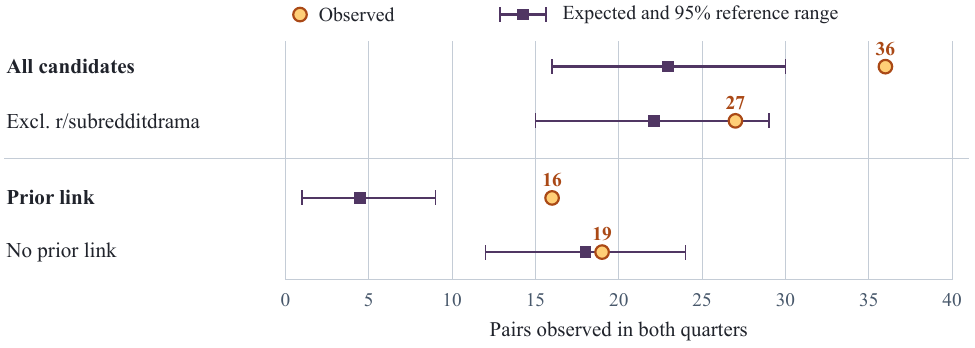}
\caption{\textbf{Repeated pairings with alternatives at both dates.} Whiskers show the central 95\% of 9,999 joint reassignments of both quarters. The upper rows start with 664 candidates and retain 440 after excluding the largest contributor to the centered overlap. The lower rows divide the 644 candidates with a full preceding quarter according to whether either destination linked to the other in a post body. Squares sum exact pair probabilities.}
\label{fig:prior}
\end{figure}

For the two games, the probability of a later pairing given the observed start is one in three. The probability of this particular pair occurring at both dates when both sets of posts are redrawn is one in nine. Summing the products of the two probabilities over all 664 candidates gives 22.95 expected repeats. The central 95\% of 9,999 reassignments ranged from 16 to 30 (Figure~\ref{fig:prior}).

We identified r/subredditdrama after inspecting each forum's contribution to the centered overlap (Appendix~\ref{app:both}). It supplied 224 candidates and nine repeats against 0.84 expected. The remaining 440 candidates yielded 27 repeats against 22.12 expected, inside the range of 15 to 29.

\subsection{Pairs with an earlier direct link reverse the expected ordering}

Dropping the first transition to obtain a full preceding quarter leaves 644 candidates in 34 forums. In 184 cases at least one destination had linked to the other. Under reassignment their expected repeat rate was \emph{lower} than for the other 460 candidates (2.42\% versus 3.92\%). In the actual posts it was \emph{higher} (8.70\% versus 4.13\%).

The two groups contributed 16 repeats against 4.46 expected and 19 against 18.01, respectively. The observed gap of 4.57 percentage points exceeds the reference range of $-3.91$ to $1.20$ points. In 12 of the 16 linked repeats the earlier link ran in just one direction. The remaining four, including the games, had links in both directions.

Six of the 16 linked repeats came from r/subredditdrama. Excluding it leaves ten repeats among 122 linked candidates and 16 among 300 others. The gap of 2.86 percentage points still exceeds the upper reference limit of 1.40 points (Table~\ref{tab:gaps}). The linked group alone contributed ten repeats against 4.14 expected.

\paragraph{Counting title links changes the comparison.} Adding titles leaves all 644 candidates and 35 repeats intact. It reclassifies 113 candidates, including five repeats, as linked. The full gap stays positive at 3.04 points. Without r/subredditdrama, 12 of 203 linked pairs repeat (5.91\%) against 14 of 219 others (6.39\%). The gap of $-0.48$ points falls inside the range of $-6.25$ to $0.82$. The linked count still exceeds its own expectation of 7.40, even though the observed rate is now lower than for the other pairs.

Including titles increases the number of cases with both destinations present later from 808 to 1,202. The 269 joint returns then represent 22.38\% of those cases, down from 33.29\%. The counts required at both dates (165) and open at both dates (36) do not change. We return to body links for the remaining comparisons.

Activity and shared history offer two further checks. Requiring both destinations to have sent a link in the preceding quarter leaves 13 linked repeats against 3.03 expected and ten others against 8.68. Restricting attention to pairs that had shared no post in \emph{any} forum in that quarter leaves eight linked repeats against 2.65 expected and 13 others against 11.63. Giving each of the 36 source-quarters containing both types of candidates equal weight yields a gap of 6.79 points, near the upper reference limit of 6.73. After excluding r/subredditdrama this comparison falls inside its reference range (Appendix~\ref{app:mix}).

\section{How much does the identity of a returning pair add?}

Two forums might each present four candidate pairs. One might present three with a prior link, the other just one. Even if both present three linked pairs, they might differ in how often they return to the original names. To separate these comparisons, we fix the first quarter's actual pairings. Of 644 candidates, 76 met the starting criterion. Of these, 29 had a prior link and 47 did not.

We compare the same 76 starts under three rules. First, we keep each destination's later frequency at each list length. Second, we also keep the total number of distinct candidate pairs that appeared together later in that forum. If four appeared, any feasible four will do. Third, we also keep the counts with and without prior links. If three of the four had a link, the alternatives must include three linked pairs. Each candidate counts once, even if several posts name it.

\begin{figure}[!htbp]
\centering
\includegraphics[width=\linewidth]{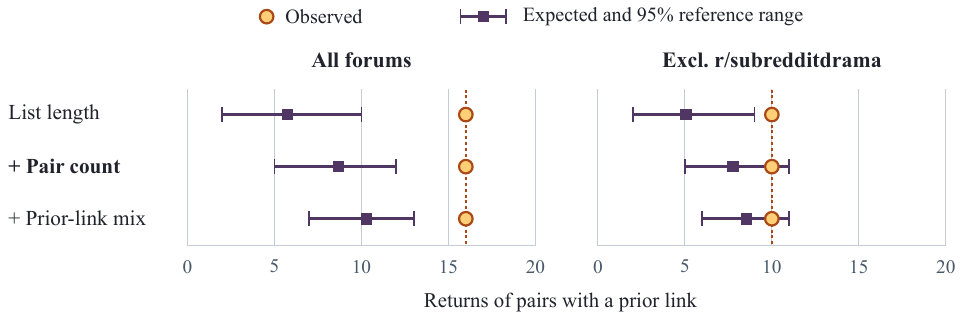}
\caption{\textbf{Returns of pairs with a prior link.} Squares and whiskers show exact means and central 95\% reference ranges for the same initial pairs in each panel. The first row fixes destination frequencies by list length, the second adds the later candidate count and the third adds the split by prior link. Circles show the 16 returns among 29 linked starts in all forums and ten among 22 after the exclusion.}
\label{fig:mix}
\end{figure}

Among the 29 linked starts, 16 returned. The expected count rises from 5.74 to 8.69 when we match the later total and to 10.28 when we match its composition. The 16 observed returns exceed all three ranges (Figure~\ref{fig:mix}). Among the other 47 starts, 19 returned, close to the 19.05 expected once we match the total.

Outside r/subredditdrama, ten of 22 linked starts returned. The expectation rises from 5.05 to 7.77 and then to 8.53. The observed count already lies inside the range of 5 to 11 when only the total is added. Matching the split by prior link raises the lower limit to six. At this last step only 13 of the 22 pairs can still change status. Four must return and five cannot. The remaining variation comes from 11 transitions in seven forums. These data leave considerable uncertainty about the identity of the partners.

\Needspace{9\baselineskip}
\paragraph{When all the pairs change.} We can also ask directly how often a forum continues to pair previously linked communities while changing every pair. Outside r/subredditdrama, 20 transitions began with at least one such pair. In 15, the forum presented at least one linked pair again. Ten retained an original pair. In the other five, spread over four forums, all the linked pairs changed.

Under the size-specific frequencies alone we expect 9.97 transitions with linked pairs at both dates (range 6 to 14). Matching the later total raises that expectation to 13.10 (10 to 16), bringing the 15 observed transitions within range. For complete turnover the two expectations are 4.94 and 5.37, both close to the five observed (Table~\ref{tab:turnover}). Once we fix the linked count itself, the recurrence of that category is already determined.

\section{What survives a change of perspective?}

\subsection{Different ways of remembering the same pair}

A recurring list can enter the analysis in several quarters. We returned to the forward comparison and allowed a source and pair to enter only in their first eligible quarter. Among the 698 cases with both destinations present again, 205 shared a post, against 187.43 expected. We also collapsed identical destination sets with identical released text-property vectors within a source-quarter, then recomputed the margins. The observed total stayed at 269 and the expected count changed by less than one tenth. Removing later posts that matched an earlier set and vector across the quarter boundary left 267 returns against 248.41 expected.

Exact matches are a limited test of repeated content. Two different texts can share a vector of features and slightly edited copies can differ on that vector. The archive omits the account behind the post and the text of the link. We can locate repeated placement in the publication record even when we cannot distinguish a standing thread from different writers responding to a recurring topic.

If we first average within each of the 328 sources where both destinations reappeared, the observed and expected rates become 34.65\% and 33.78\%. The difference shrinks from 2.39 to 0.88 points, with a source-resampling interval of 0.11 to 1.73. This comparison gives a forum contributing one case the same weight as a forum contributing dozens.

\subsection{How close in time must the alternatives be?}

Two communities on similar lists months apart may belong to different stories. Research on event-driven attention \cite{desiderio2025} and on the timing and size of temporal motifs \cite{lotito2026} motivates a narrower comparison. Restricting possible partners to seven-day blocks within the follow-up quarter leaves only 23 of the 808 cases open at the quarter-start origin (Table~\ref{tab:coarsening}). Of these, 15 returned against 7.63 expected. Moving the weekly boundary one day at a time leaves between 21 and 26 open cases. Much of the room for changing partners comes from allowing destinations to move between weeks.

Moving the quarter boundary can change both the pair we start with and its later partners \cite{krings2012,cheng2014}. Over eleven comparable starts, shifting the periods by one or two months reduces the forward difference from 2.37 points to 1.25 or 1.33. Both shifted source-resampling intervals include zero. For prior body links, over ten comparable starts at three calendar origins, the linked group accounts for 13 to 16 repeats against 3.82 to 4.20 expected. Among the others observed and expected counts differ by less than one at each origin (Appendix~\ref{app:checks}).

\Needspace{27\baselineskip}
\section{What a repeated pairing records}

Following the two links separately gives the same answer in 808 cases. Both destinations reappeared. Keeping the post boundaries shows that in 539 of those cases they never shared a post in the next quarter. Even among the 269 that did, the same outward sign of continuity can arise under very different constraints.

A count of successive appearances measures continuing visibility \cite{choo2022}. Our analysis adds a way to decide which individual repeats supply evidence about the choice of partners. With list lengths and destination totals given, 59 pairings were required at both dates. Adding each destination's count of appearances alone made another 83 unavoidable, bringing the total to 142. Keeping its frequency at every list length added just 23 more, for a total of 165. How often a community appears alone may itself deserve explanation.

The 36 repeats that could change at both dates offer a sharper test of which partners recur. Earlier work relates co-linking to connections between destinations \cite{vaughan2007} and distinguishes prior interaction from repeated selection by a sender \cite{lerner2023}. Here the pairs with a prior body link repeated more often than other candidates, reversing the order expected from their list frequencies. The evidence for the return of particular partners depends heavily on one forum. Outside it, matching the total number of candidate pairs already puts the ten linked returns inside the reference range. Including title links also reverses the observed ordering outside that forum.

A shared topic, an overlapping audience or a recurring comparison could account for both the earlier links between the game communities and their later joint appearances. We also observed forums that presented linked pairs in both quarters while changing every pair. The frequency of that outcome was compatible with the later candidate totals. Two adjacent quarters cannot establish whether a type of relationship lasts longer than a particular pairing.

The archive records public links on one platform. Communities differ in topic and in how their relations change \cite{teblunthuis2025}. Coverage limits what we can infer about participants \cite{proferes2021}. For researchers who already record link totals and list lengths by source and period, one additional count is worth retaining. How often does each destination appear on its own? In this archive that count changed which pairs could have been separated.

\section*{Data and analytical materials}
Stanford SNAP provides the \href{https://snap.stanford.edu/data/soc-RedditHyperlinks.html}{Reddit Hyperlink Network}. The main analysis uses the body file. The sensitivity analysis adds the title file. The computational appendix describes the construction of the samples, the reference distributions and independent checks on the counts \cite{schoch2024}. The study uses public records and involves no new recruitment or manual annotation. Codex assisted with code, analysis and language auditing. Claude Code assisted with earlier audits. The author is responsible for the manuscript.

\bibliographystyle{ferrix-numeric}
\bibliography{references}

@article{benson2018,
  author = {Benson, Austin R. and Abebe, Rediet and Schaub, Michael T. and Jadbabaie, Ali and Kleinberg, Jon},
  title = {Simplicial closure and higher-order link prediction},
  year = {2018},
  journal = {Proceedings of the National Academy of Sciences},
  volume = {115},
  number = {48},
  pages = {E11221--E11230},
  doi = {10.1073/pnas.1800683115},
  url = {https://doi.org/10.1073/pnas.1800683115}
}

@article{bianchi2024,
  author = {Bianchi, Federica and Filippi-Mazzola, Edoardo and Lomi, Alessandro and Wit, Ernst C.},
  title = {Relational event modeling},
  year = {2024},
  journal = {Annual Review of Statistics and Its Application},
  volume = {11},
  pages = {297--319},
  doi = {10.1146/annurev-statistics-040722-060248},
  url = {https://doi.org/10.1146/annurev-statistics-040722-060248}
}

@article{cheng2014,
  author = {Cheng, Tao and Adepeju, Monsuru},
  title = {Modifiable temporal unit problem (MTUP) and its effect on space-time cluster detection},
  year = {2014},
  journal = {PLOS ONE},
  volume = {9},
  number = {6},
  pages = {e100465},
  doi = {10.1371/journal.pone.0100465},
  url = {http://dx.doi.org/10.1371/journal.pone.0100465}
}

@inproceedings{choo2022,
  author = {Choo, Hyunjin and Shin, Kijung},
  title = {On the Persistence of Higher-Order Interactions in Real-World Hypergraphs},
  year = {2022},
  booktitle = {Proceedings of the 2022 SIAM International Conference on Data Mining (SDM)},
  pages = {163--171},
  doi = {10.1137/1.9781611977172.19},
  url = {https://doi.org/10.1137/1.9781611977172.19}
}

@article{cimini2022,
  author = {Cimini, Giulio and Carra, Alessandro and Didomenicantonio, Luca and Zaccaria, Andrea},
  title = {Meta-validation of bipartite network projections},
  year = {2022},
  journal = {Communications Physics},
  volume = {5},
  number = {1},
  pages = {76},
  doi = {10.1038/s42005-022-00856-9},
  url = {https://doi.org/10.1038/s42005-022-00856-9}
}

@article{desiderio2025,
  author = {Desiderio, Antonio and Mancini, Anna and Cimini, Giulio and Di Clemente, Riccardo},
  title = {Highly engaging events reveal semantic and temporal compression in online community discourse},
  year = {2025},
  journal = {PNAS Nexus},
  volume = {4},
  number = {3},
  pages = {pgaf056},
  doi = {10.1093/pnasnexus/pgaf056},
  url = {http://dx.doi.org/10.1093/pnasnexus/pgaf056}
}

@article{dev2020,
  author = {Devarakonda, Sitaram and Bradley, James R. and Korobskiy, Dmitriy and Warnow, Tandy and Chacko, George},
  title = {Frequently cocited publications: Features and kinetics},
  year = {2020},
  journal = {Quantitative Science Studies},
  volume = {1},
  number = {3},
  pages = {1223--1241},
  doi = {10.1162/qss_a_00075},
  url = {https://doi.org/10.1162/qss_a_00075}
}

@article{friemel2023,
  author = {Friemel, Thomas N and Neuberger, Christoph},
  title = {The public sphere as a dynamic network},
  year = {2023},
  journal = {Communication Theory},
  volume = {33},
  number = {2–3},
  pages = {92--101},
  doi = {10.1093/ct/qtad003},
  url = {http://dx.doi.org/10.1093/ct/qtad003}
}

@article{gale1957,
  author = {Gale, David},
  title = {A theorem on flows in networks},
  year = {1957},
  journal = {Pacific Journal of Mathematics},
  volume = {7},
  number = {2},
  pages = {1073--1082},
  doi = {10.2140/pjm.1957.7.1073},
  url = {https://doi.org/10.2140/pjm.1957.7.1073}
}

@article{gallo2024,
  author = {Gallo, Luca and Lacasa, Lucas and Latora, Vito and Battiston, Federico},
  title = {Higher-order correlations reveal complex memory in temporal hypergraphs},
  year = {2024},
  journal = {Nature Communications},
  volume = {15},
  number = {1},
  pages = {4754},
  doi = {10.1038/s41467-024-48578-6},
  url = {http://dx.doi.org/10.1038/s41467-024-48578-6}
}

@article{gauvin2022,
  author = {Gauvin, Laetitia and G{\'{e}}nois, Mathieu and Karsai, M{\'{a}}rton and Kivel{\"{a}}, Mikko and Takaguchi, Taro and Valdano, Eugenio and Vestergaard, Christian L.},
  title = {Randomized reference models for temporal networks},
  year = {2022},
  journal = {SIAM Review},
  volume = {64},
  number = {4},
  pages = {763--830},
  doi = {10.1137/19M1242252},
  url = {http://dx.doi.org/10.1137/19M1242252}
}

@article{hagar2022,
  author = {Hagar, Nick and Shaw, Aaron},
  title = {Concentration without cumulative advantage: The distribution of news source attention in online communities},
  year = {2022},
  journal = {Journal of Communication},
  volume = {72},
  number = {6},
  pages = {675--686},
  doi = {10.1093/joc/jqac032},
  url = {https://doi.org/10.1093/joc/jqac032}
}

@article{iacopini2024,
  author = {Iacopini, Iacopo and Karsai, M{\'{a}}rton and Barrat, Alain},
  title = {The temporal dynamics of group interactions in higher-order social networks},
  year = {2024},
  journal = {Nature Communications},
  volume = {15},
  number = {1},
  pages = {7391},
  doi = {10.1038/s41467-024-50918-5},
  url = {https://doi.org/10.1038/s41467-024-50918-5}
}

@article{jacomy2014,
  author = {Jacomy, Mathieu and Venturini, Tommaso and Heymann, Sebastien and Bastian, Mathieu},
  title = {ForceAtlas2, a Continuous Graph Layout Algorithm for Handy Network Visualization Designed for the Gephi Software},
  year = {2014},
  journal = {PLoS ONE},
  volume = {9},
  number = {6},
  pages = {e98679},
  doi = {10.1371/journal.pone.0098679},
  url = {https://doi.org/10.1371/journal.pone.0098679}
}

@article{krings2012,
  author = {Krings, Gautier and Karsai, M{\'{a}}rton and Bernhardsson, Sebastian and Blondel, Vincent D and Saram{\"{a}}ki, Jari},
  title = {Effects of time window size and placement on the structure of an aggregated communication network},
  year = {2012},
  journal = {EPJ Data Science},
  volume = {1},
  number = {1},
  pages = {4},
  doi = {10.1140/epjds4},
  url = {http://dx.doi.org/10.1140/epjds4}
}

@article{krohn2022,
  author = {Krohn, Rachel and Weninger, Tim},
  title = {Subreddit links drive community creation and user engagement on Reddit},
  year = {2022},
  journal = {Proceedings of the International AAAI Conference on Web and Social Media},
  volume = {16},
  pages = {536--547},
  doi = {10.1609/icwsm.v16i1.19313},
  url = {http://dx.doi.org/10.1609/icwsm.v16i1.19313}
}

@inproceedings{kumar2018,
  author = {Kumar, Srijan and Hamilton, William L. and Leskovec, Jure and Jurafsky, Dan},
  title = {Community interaction and conflict on the web},
  year = {2018},
  booktitle = {Proceedings of the 2018 World Wide Web Conference},
  pages = {933--943},
  publisher = {ACM Press},
  doi = {10.1145/3178876.3186141},
  url = {http://dx.doi.org/10.1145/3178876.3186141}
}

@article{lerner2023,
  author = {Lerner, J{\"{u}}rgen and Lomi, Alessandro},
  title = {Relational hyperevent models for polyadic interaction networks},
  year = {2023},
  journal = {Journal of the Royal Statistical Society Series A: Statistics in Society},
  volume = {186},
  number = {3},
  pages = {577--600},
  doi = {10.1093/jrsssa/qnac012},
  url = {http://dx.doi.org/10.1093/jrsssa/qnac012}
}

@article{lernercitation2025,
  author = {Lerner, J{\"{u}}rgen and H{\^{a}}ncean, Marian-Gabriel and Lomi, Alessandro},
  title = {Relational hyperevent models for the coevolution of coauthoring and citation networks},
  year = {2025},
  journal = {Journal of the Royal Statistical Society Series A: Statistics in Society},
  volume = {188},
  number = {2},
  pages = {583--607},
  doi = {10.1093/jrsssa/qnae068},
  url = {http://dx.doi.org/10.1093/jrsssa/qnae068}
}

@article{lernertemporal2025,
  author = {Lerner, J{\"{u}}rgen and H{\^{a}}ncean, Marian-Gabriel and Perc, Matja{\v{z}}},
  title = {Modeling temporal hypergraphs},
  year = {2025},
  journal = {Journal of Complex Networks},
  volume = {13},
  number = {6},
  pages = {cnaf054},
  doi = {10.1093/comnet/cnaf054},
  url = {http://dx.doi.org/10.1093/comnet/cnaf054}
}

@misc{lotito2026,
  author = {Lotito, Quintino Francesco and Betti, Lorenzo and Battiston, Federico and Italiano, Giuseppe Francesco},
  title = {Motifs in temporal hypergraphs},
  year = {2026},
  howpublished = {arXiv},
  note = {Preprint},
  archivePrefix = {arXiv},
  eprint = {2609.12175},
  version = {1},
  doi = {10.48550/arXiv.2609.12175},
  url = {https://arxiv.org/abs/2609.12175}
}

@article{miller2013,
  author = {Miller, Jeffrey W. and Harrison, Matthew T.},
  title = {Exact sampling and counting for fixed-margin matrices},
  year = {2013},
  journal = {The Annals of Statistics},
  volume = {41},
  number = {3},
  pages = {1569--1592},
  doi = {10.1214/13-AOS1131},
  url = {https://doi.org/10.1214/13-AOS1131}
}

@article{neal2021,
  author = {Neal, Zachary P. and Domagalski, Rachel and Sagan, Bruce},
  title = {Comparing alternatives to the fixed degree sequence model for extracting the backbone of bipartite projections},
  year = {2021},
  journal = {Scientific Reports},
  volume = {11},
  number = {1},
  pages = {23929},
  doi = {10.1038/s41598-021-03238-3},
  url = {http://dx.doi.org/10.1038/s41598-021-03238-3}
}

@article{pak2020,
  author = {Pak, Chankyung and Cotter, Kelley and DeCook, Julia R.},
  title = {Intermedia reliance and sustainability of emergent media: A large-scale analysis of American news outlets' external linking behaviors},
  year = {2020},
  journal = {International Journal of Communication},
  volume = {14},
  pages = {3546--3568},
  url = {https://ijoc.org/index.php/ijoc/article/view/13040}
}

@article{park2003,
  author = {Park, Han Woo and Thelwall, Mike},
  title = {Hyperlink Analyses of the World Wide Web: A Review},
  year = {2003},
  journal = {Journal of Computer-Mediated Communication},
  volume = {8},
  number = {4},
  pages = {JCMC843},
  doi = {10.1111/j.1083-6101.2003.tb00223.x},
  url = {https://doi.org/10.1111/j.1083-6101.2003.tb00223.x}
}

@article{preti2024,
  author = {Preti, Giulia and Fazzone, Adriano and Petri, Giovanni and De Francisci Morales, Gianmarco},
  title = {Higher-order null models as a lens for social systems},
  year = {2024},
  journal = {Physical Review X},
  volume = {14},
  number = {3},
  pages = {031032},
  doi = {10.1103/PhysRevX.14.031032},
  url = {https://doi.org/10.1103/PhysRevX.14.031032}
}

@article{proferes2021,
  author = {Proferes, Nicholas and Jones, Naiyan and Gilbert, Sarah and Fiesler, Casey and Zimmer, Michael},
  title = {Studying Reddit: A systematic overview of disciplines, approaches, methods, and ethics},
  year = {2021},
  journal = {Social Media + Society},
  volume = {7},
  number = {2},
  pages = {1--14},
  doi = {10.1177/20563051211019004},
  url = {https://doi.org/10.1177/20563051211019004}
}

@article{ramirez2026,
  author = {Ramirez, Luc{\'{i}}a S. and Aliakbarisani, Roya and Serrano, M. {\'{A}}ngeles and Bogu{\~{n}}{\'{a}}, Mari{\'{a}}n},
  title = {Extracting the transitivity backbone of bipartite networks},
  year = {2026},
  journal = {Nature Communications},
  volume = {17},
  number = {1},
  pages = {8111},
  doi = {10.1038/s41467-026-74723-4},
  url = {http://dx.doi.org/10.1038/s41467-026-74723-4}
}

@article{ryser1957,
  author = {Ryser, H. J.},
  title = {Combinatorial Properties of Matrices of Zeros and Ones},
  year = {1957},
  journal = {Canadian Journal of Mathematics},
  volume = {9},
  pages = {371--377},
  doi = {10.4153/CJM-1957-044-3},
  url = {https://doi.org/10.4153/CJM-1957-044-3}
}

@article{schoch2024,
  author = {Schoch, David and Chan, Chung-hong and Wagner, Claudia and Bleier, Arnim},
  title = {Computational reproducibility in computational social science},
  year = {2024},
  journal = {EPJ Data Science},
  volume = {13},
  pages = {75},
  doi = {10.1140/epjds/s13688-024-00514-w},
  url = {https://doi.org/10.1140/epjds/s13688-024-00514-w}
}

@article{small1973,
  author = {Small, Henry},
  title = {Co-citation in the scientific literature: A new measure of the relationship between two documents},
  year = {1973},
  journal = {Journal of the American Society for Information Science},
  volume = {24},
  number = {4},
  pages = {265--269},
  doi = {10.1002/asi.4630240406},
  url = {https://doi.org/10.1002/asi.4630240406}
}

@inproceedings{teblunthuis2025,
  author = {TeBlunthuis, Nathan},
  title = {Niche dynamics in complex online community ecosystems},
  year = {2025},
  booktitle = {Proceedings of the International AAAI Conference on Web and Social Media},
  volume = {19},
  pages = {1880--1892},
  doi = {10.1609/icwsm.v19i1.35907},
  url = {https://doi.org/10.1609/icwsm.v19i1.35907}
}

@article{vaughan2007,
  author = {Vaughan, Liwen and Kipp, Margaret E. I. and Gao, Yijun},
  title = {Why are Websites co-linked? The case of Canadian universities},
  year = {2007},
  journal = {Scientometrics},
  volume = {72},
  number = {1},
  pages = {81--92},
  doi = {10.1007/s11192-007-1707-y},
  url = {https://doi.org/10.1007/s11192-007-1707-y}
}
\clearpage
\startappendix
\section{The record behind the comparisons}\label{app:population}

We use \texttt{soc-redditHyperlinks-body.tsv} for the main analysis and add \texttt{soc-redditHyperlinks-title.tsv} for the sensitivity check. A row gives the source, target, post identifier, timestamp, sentiment and 86 post features. The source, timestamp and properties agree within each body post. Ties between posts require no ordering.

Let \(t=0\) denote January--March 2014. The complete initial quarters range from \(0\) to \(11\) and the follow-ups from \(1\) to \(12\). There are 7,720 two-destination posts in the initial quarters. For a particular source, quarter and pair, 12 such posts would give the same single start as one post. The 7,202 starts occupy 5,169 source-quarters. The 808 cases with both destinations present later occupy 570 source-quarters.

\begin{table}[!htbp]
\centering
\caption{\textbf{Cases and candidate pairs.} A case counts a source, an unordered pair and a starting quarter. The lower panel allows pairs other than the ones actually observed at the start.}
\label{tab:frames}
\begin{tabularx}{\linewidth}{@{}Xrr@{}}
\toprule
Population & Units & Sources\\
\midrule
Observed initial two-destination sets & 7,202 & 3,221\\
Both destinations present in the later quarter & 808 & 328\\
Joint post possible but avoidable later & 99 & 40\\
Observed returns across all cases & 269 & 140\\
\midrule
Feasible initial pairs with both destinations present later & 4,615 & 353\\
Both the initial and later pairing can vary & 664 & 35\\
\quad Of these, paired in both quarters & 36 & 19\\
\quad With a complete preceding quarter, all outcomes & 644 & 34\\
\bottomrule
\end{tabularx}
\end{table}

To construct the lower panel of Table~\ref{tab:frames}, take each source and quarter and list the destinations appearing on a two-place post and present in any post in the following quarter. Enumerate unordered pairs of those names. An initial pair is feasible if some assignment of names to the two-place posts yields the pair while keeping each name's frequency in those posts. The size-specific constraints leave this candidate set invariant. Restricting the 4,615 candidates to actual initial pairs recovers exactly the 808 cases.

\paragraph{The opening figure.} A pair occupies one line across all sources and dates. To be marked gold, its two appearances must occur in the same source across adjacent quarters. We used Gephi's ForceAtlas2 algorithm with equal edge weights, seed 20261227, 550 steps, linear attraction, scaling 6, strong gravity 0.09 and Barnes--Hut parameter 1.1. An overlap-removal step separated points. The layout ignored recurrence status. Vertex size increases with degree. Positions carry no measured distance or group membership. We reopened the local Gephi project and checked its coordinates, attributes and every line against the aggregate construction.

The example in panel b was selected after inspection for its simple alternatives and earlier direct links. The 58 recorded posts in r/dotamasterrace in 2015 Q3 include two two-place posts and 56 singletons. The corresponding counts in Q4 are two and 39. In Q3 the two focal destinations appear 18 and 17 times, respectively, and in Q4 they appear 13 and 11 times. One appearance of each is on a two-place list in each quarter.

\section{When can a pair be separated?}\label{app:bounds}

\subsection{Equal-size posts}

Consider \(n\) labeled posts of size \(k\geq 2\) in one forum and time cell. Let \(a,b\) count appearances of \(A,B\) and let \(c_1\geq c_2\geq\cdots\) be the remaining destination counts, padded with zeros. The observed posts guarantee feasible margins.
\Needspace{5\baselineskip}
The number \(Z\) of joint posts has sharp bounds
\begin{equation}
 \max(0,a+b-n)\ \le Z\ \le
 \min\!\left(a,b,\ n(k-1)-\sum_{j=1}^{k-1}c_j\right).
 \label{eq:limits}
\end{equation}
To see why, place \(A\) and \(B\) on \(z\) shared rows, \(a-z\) and \(b-z\) rows containing just one of the two, and neither on the remaining rows. Nonnegative row counts require \(\max(0,a+b-n)\le z\le\min(a,b)\). The residual capacities for the other destinations are
\[
  \underbrace{k-2,\ldots,k-2}_{z},\qquad
  \underbrace{k-1,\ldots,k-1}_{a+b-2z},\qquad
  \underbrace{k,\ldots,k}_{n-a-b+z}.
\]
Given these capacities \(r_i\), the Gale--Ryser inequalities require
\(\sum_{j=1}^{h}c_j\leq\sum_i\min(h,r_i)\) at every prefix \(h\), with equal totals. For \(h\leq k-2\) the right side is \(nh\), sufficient since a name appears at most once per post. For \(h\geq k\) it equals total remaining capacity. At \(h=k-1\) it is \(n(k-1)-z\). This yields the last term in the upper bound and proves that every integer between the endpoints can be realized.

Size-one posts contribute no overlap. We sum the minima and maxima for the same pair across cells. A positive minimum requires a return. A zero maximum rules one out. Otherwise either outcome is feasible. The endpoints apply to one pair at a time. Different pairs share the same places and may be unable to attain their endpoints simultaneously.

\subsection{Unequal-size posts}

For the later quarter we test whether two destinations can stay apart on lists of \emph{all} lengths. Within each allowed group of posts merge the two columns into one of sum \(a+b\). Feasibility of the binary margins is necessary and sufficient. The merged column can be split into two disjoint columns of sums \(a\) and \(b\).

At the start, only an exact two-place post counts. Let \(n_k\) be the number of posts of length \(k\) in the group that includes length two. Now \(a,b\) count appearances in this group. The pair can avoid this exact list precisely when
\[
 a+b\;\leq\; n_1+n_2+2\sum_{k\geq3}n_k .
\]
Each one- or two-place post can take at most one of the two names if the event is to be avoided. A longer post can take both. For sufficiency, suppose a two-place post still contains the pair. The inequality guarantees spare capacity for one of its names in another post. Exchange that name for a third destination in the other post. This removes one such pairing without creating another. Iterate until all are removed.

To test whether a later meeting is possible, put both names in a largest row. If they can meet in another row, exchange each missing name for one present in the largest row and absent from the joint row. The row sizes ensure such a name exists. Fill spare places with the highest-frequency remaining names and test feasibility of the residual margins. A lower-frequency name can always be exchanged for an omitted higher-frequency one using a different row.

\begin{table}[!htbp]
\centering
\caption{\textbf{Fixing destinations' use in different kinds of posts.} Each row retains the same 808 cases and all later post sizes. The last column counts observed returns among the open cases.}
\label{tab:coarsening}
\begin{tabularx}{\linewidth}{@{}Xrrrr@{}}
\toprule
Frequency classes & Ruled out & Required & Open & Open returns\\
\midrule
All sizes pooled & 137 & 89 & 582 & 180\\
One versus two or more & 449 & 180 & 179 & 89\\
One, two, three or more & 467 & 196 & 145 & 73\\
Every exact size & 489 & 220 & 99 & 49\\
Exact size and seven-day block & 531 & 254 & 23 & 15\\
\bottomrule
\end{tabularx}
\end{table}

Separating singleton posts from the rest removes 403 of the 582 open cases (Table~\ref{tab:coarsening}). The 448 pairs with a destination named only alone differ from the 448 with a destination named just once. A single appearance can be on a list, and several appearances can all be singletons.

\section{Counting possible lists}\label{app:count}

Write \(N(\mathbf r,\mathbf c)\) for the number of labeled binary matrices with row capacities \(\mathbf r\) and column sums \(\mathbf c\). Let \(\mathbf r(z)\) be the residual capacities above. For each feasible \(z\) the count of ways to place the pair and complete the other columns is
\begin{equation}
 W_z=\binom{n}{a}\binom{a}{z}\binom{n-a}{b-z}
           N\bigl(\mathbf r(z),\mathbf c\bigr),\qquad
 \Pr(Z=z)=W_z\big/\sum_j W_j .
 \label{eq:counts}
\end{equation}
Rows have labels even when their destination sets coincide. There is no ordering of destinations inside a post. A cell with one feasible value gives that value probability one.

The recursion groups rows by remaining capacity. With \(h_j\) rows of capacity \(j\), placing a column of degree \(d\) requires choosing \(u_j\leq h_j\) rows from each positive class, with \(\sum_{j\geq1} u_j=d\). Each choice of counts has multiplicity \(\prod_j\binom{h_j}{u_j}\). Chosen rows move down one capacity class. Multiply the multiplicity by the number of completions from that state and sum over feasible choices. When the remaining columns all have degree one, their assignments give the multinomial count. We use integer counts and rational probabilities for each cell and floating point for aggregation.

For a pair let \(f_h\) be the law of overlap in cell \(h\). The chance of at least one joint post is \(1-\prod_h f_h(0)\). Write \(m\) for the smaller full-quarter count of the two destinations, including singleton posts. At least one name appears only with the other if total overlap equals \(m\). This event has probability zero if the cell maxima sum to less than \(m\). Otherwise its probability is the product of the masses at those maxima. In that event, both destinations appear exclusively together when the total counts agree. Just one does when they differ. Subtracting this coverage probability from the probability of any joint post gives the probability of a meeting with separate appearances of both names. This assigns each alternative grouping to its own outcome category.

\subsection{Independent computation}

A second implementation reads the TSV by column position and groups rows by the original post identifier. It fills residual matrices one row at a time, grouping destinations by their remaining counts. It checks feasible overlaps by greedy realization. A separate expression for the chance of no joint post follows by splitting a merged column into disjoint labeled columns.
\[
 \Pr(Z=0)=
 \frac{\binom{a+b}{a}N(\mathbf k,(a+b,\mathbf c))}
 {N(\mathbf k,(a,b,\mathbf c))},\qquad \mathbf k=(k,\ldots,k).
\]
The two implementations agree on the counts, every plotted edge category and the expected returns, including the three types of separate use. Differences in checked totals are below \(10^{-10}\). We also enumerated 1,877 feasible margin profiles with four destinations and up to four posts to check both avoidance criteria. For the 269 returns under each of the four restrictions we independently checked feasibility by maximum flow. Each name can fill at most \(n_k\) slots among posts of size \(k\). When overlap is forbidden, \(A\) and \(B\) also share a capacity of \(n_k\). Within each length the row sums are equal, so these column limits and the total \(k n_k\) suffice by Gale--Ryser. All four classifications of each of the 269 returns agreed.

A distinct comparison preserves the later sets intact and permutes names on whole destination columns. Among names used equally often in the quarter, 319 cases are open, 107 of these return, and the expected count across all 808 is 219.64. Requiring identical frequency profiles by size leaves 42 open cases, 29 of which return, and an expectation of 253.41. These expectations average over ordered assignments of the two names to eligible distinct columns. The observed count remains 269.

\section{Reassigning both quarters}\label{app:both}

For candidate \(i\), let \(X_i\) indicate an initial joint two-place post and \(Y_i\) any joint post in the next quarter. Denote their respective probabilities under the size-specific margins by \(p_i,q_i\). We draw the two quarters independently conditional on their margins. The expected number of repeats is then \(\sum_i p_iq_i\). With the initial pairings observed it is \(\sum_i X_iq_i\). For the 664 candidates with alternatives at both dates these expectations are 22.95 and 21.52. The latter holds the 78 observed initial pairings fixed.

A separate diagnostic asks whether the two periods' departures from their own expectations align. We sum the identity
\begin{equation}
 X_iY_i-p_iq_i=(X_i-p_i)q_i+p_i(Y_i-q_i)+(X_i-p_i)(Y_i-q_i)
 \label{eq:decomp}
\end{equation}
over all 4,615 candidates. This gives \(269-236.59=13.11+7.01+12.29\) up to rounding. The first two terms can be positive when actual pairs at either date are easy to form at the other. The final term records alignment of the two deviations. It vanishes when either indicator is fixed, so its entire value comes from the 664 candidates open at both dates.

The largest absolute source contribution to the centered sum was 7.77 from r/subredditdrama. Removing individual sources in turn leaves sums between 4.52 and 12.99. The full reference range is $[-4.91,5.22]$. After dropping the largest contributor the observed sum is 4.52 and its corresponding range is $[-4.75,4.91]$. We selected the source for this influence diagnostic after seeing the estimates.

\begin{table}[!htbp]
\centering
\caption{\textbf{Pairing at both dates.} Both quarters are redrawn. Alternating starting quarters give two series in which no transitions within a series overlap.}
\label{tab:dual}
\begin{tabularx}{\linewidth}{@{}Xrrrr@{}}
\toprule
Subset & Candidates & Repeats & Expected & Centered sum\\
\midrule
All open at both dates & 664 & 36 & 22.95 & 12.29\\
Omitting r/subredditdrama & 440 & 27 & 22.12 & 4.52\\
First six starts & 226 & 8 & 5.07 & 2.59\\
Last six starts & 438 & 28 & 17.89 & 9.69\\
Starts in Q1 or Q3 & 320 & 12 & 7.33 & 3.15\\
Starts in Q2 or Q4 & 344 & 24 & 15.63 & 9.14\\
\bottomrule
\end{tabularx}
\end{table}

To draw a uniform assignment we select each capacity allocation with probability proportional to its multiplicity times its number of completions. Within each capacity class, we then choose the indicated number of rows uniformly. This gives every completion the same probability by induction. We sample cells that can alter a queried indicator, integrating out the rest. The 9,999 draws use seed 180121 and 236 relevant source-quarter-size cells. In each draw the same incidence matrix is used for every pair in a cell, including when the quarter ends one transition and begins the next. The simulated mean over the 664 candidates is 22.93. The largest absolute difference between a simulated marginal probability and its exact counterpart is 0.0131.

For the forward comparison we evaluate later reassignments against each transition's observed initial lists. The simulated number of returns among the 99 open cases has mean 29.70 and central range 22--37. The corresponding 95\% source-resampling interval for the gap among those 99 cases is 6.78 to 35.11 percentage points. We draw the contributing sources with replacement, keeping all of a drawn source's cases together. We recalculate the ratio of sums for each draw. The 9,999 draws use seed 20261227, with 20261228 for the source-equal calculation. These intervals describe sensitivity to the mix of forums. A common news event can connect several sources. The archive is an observed population of link records.

\section{Previous links and the identity of a returning pair}\label{app:mix}

Requiring a full preceding quarter removes 381 observed starts and 20 candidates open at both dates. Among observed starts with a prior link, both destinations reappeared in 15.42\% of cases, compared with 9.07\% among the others (Table~\ref{tab:history}). Conditional on both being present, 35.28\% and 31.41\% shared another post. This last comparison selects on subsequent activity.

\begin{table}[!htbp]
\centering
\caption{\textbf{Observed starts and possible pairings.} The upper panel follows actual pairings. The lower panel starts from the candidates open at both dates. Its 76 actual starts are among the 760 cases where both names reappeared. The prior link can run in either direction.}
\label{tab:history}
\begin{tabularx}{\linewidth}{@{}Xrr@{}}
\toprule
Comparison & Prior link & No prior link\\
\midrule
Observed starts with complete lookback & 2,225 & 4,596\\
\quad Both present later & 343 & 417\\
\quad Joint post later & 121 & 131\\
\midrule
Candidates open in both quarters & 184 & 460\\
\quad Actual initial pairings & 29 & 47\\
\quad Actual repeats & 16 & 19\\
\quad Expected repeats, both quarters redrawn & 4.46 & 18.01\\
\quad Expected returns, actual starting pairs fixed & 5.74 & 15.45\\
\quad Also fixing the later candidate total & 8.69 & 19.05\\
\quad Also fixing the split by prior link & 10.28 & 17.71\\
\bottomrule
\end{tabularx}
\end{table}

\FloatBarrier
\subsection{Keeping the initial pairs and changing the later lists}

Fix the initial indicators \(X_i\) in a source-transition. For each later assignment, count the candidates with \(Y_i=1\) once each, regardless of how often they share a post. Denote their number by \(M\) and the number among them with a prior link by \(L\). Both counts include candidates for which \(X_i=0\). All three comparisons retain the later size-specific margins. The second restricts \(M\) to its observed value. The third restricts both \(M\) and \(L\), thereby also fixing \(M-L\). Within each restriction the feasible assignments remain equally likely.

For each list length we count assignments by the set of candidates appearing together. We place the relevant destination columns first, grouping rows by their current contents. Selecting \(u\) of \(h\) identical rows carries weight \(\binom{h}{u}\). We count completions for the other columns by the recursion in Appendix~\ref{app:count}. Across lengths we take the union of candidate sets to avoid double counting. The code retains identities for initial pairs and for candidates possible at several lengths. It needs only class counts for the rest. We verify each total against the unrestricted matrix count and each candidate probability against its individual overlap law.

We retain the assignments satisfying the chosen count restrictions and normalize their weights. Convolution of the resulting distributions across source-transitions gives the exact forward ranges in Table~\ref{tab:conditional}. Each transition uses its own observed starting posts. These comparisons do not generate a single history of overlapping quarters. With both counts fixed, the nonoverlapping series starting in Q1 or Q3 gave six linked returns against 3.63 expected (range 2--6). Starts in Q2 or Q4 gave ten against 6.64 (5--9).

\begin{table}[!htbp]
\centering
\caption{\textbf{What changes when the number of pairs is held fixed?} The last three columns give exact means and central 95\% ranges. Each retains the preceding restrictions. The first two rows use all sources. The last two omit r/subredditdrama.}
\label{tab:conditional}
\small
\begin{tabularx}{\linewidth}{@{}Xrrrrr@{}}
\toprule
Prior link & Starts & Observed & By length & Add total & Add split\\
\midrule
Yes & 29 & 16 & 5.74 $[2,10]$ & 8.69 $[5,12]$ & 10.28 $[7,13]$\\
No & 47 & 19 & 15.45 $[11,20]$ & 19.05 $[15,23]$ & 17.71 $[14,22]$\\
\midrule
Yes, after exclusion & 22 & 10 & 5.05 $[2,9]$ & 7.77 $[5,11]$ & 8.53 $[6,11]$\\
No, after exclusion & 43 & 16 & 15.32 $[11,20]$ & 18.51 $[15,22]$ & 17.21 $[14,21]$\\
\bottomrule
\end{tabularx}
\end{table}

The class counts alone determine both return counts in 49 of the 80 source-transitions. In a class of \(n\) candidates with \(a\) initial and \(b\) later pairings, the overlap must lie between \(\max(0,a+b-n)\) and \(\min(a,b)\). In two more transitions the list margins fix both counts despite different endpoints. Thus 29 transitions permit variation in at least one return count. The number of returning linked pairs can change in 15 transitions from eight forums. After exclusion it can change in 11 of 69 transitions, from seven forums. Four of the 22 linked starts must return and five cannot. Among the other 13 we observe six returns against 4.53 expected (range 2--7).

Holding the initial pairs fixed also changes the rate comparison. After exclusion, the gap between \(10/22\) and \(16/43\) is 8.25 percentage points. It lies near the upper end of the range from \(-32.66\) to \(8.35\) points under size-specific frequencies alone. The gap in Table~\ref{tab:gaps} uses all possible starts and redraws both dates.

\subsection{When all the linked pairs change}

For each transition let \(U\) and \(V\) be the sets of prior-linked candidates actually paired at the first and second dates. Both use the same history quarter. Complete turnover means \(U\) and \(V\) are nonempty and disjoint. A new pair can share a destination with an old one. A less restrictive event requires at least one new pair in \(V\), allowing some initial pairs to return as well.

\begin{table}[!htbp]
\centering
\caption{\textbf{Recurrence of a link category and changes of partner.} Units are forum transitions with a linked pair at the start, 24 in all forums and 20 after omitting r/subredditdrama. Expectations and central 95\% ranges hold the first quarter fixed. Complete turnover is included in the last row of each panel.}
\label{tab:turnover}
\small
\begin{tabularx}{\linewidth}{@{}Xrrr@{}}
\toprule
Linked pairs in both quarters & Observed & By length & Add total\\
\midrule
Any linked pair at both dates & 19 & 13.11 $[9,17]$ & 16.83 $[14,20]$\\
\quad Complete turnover & 5 & 7.43 $[4,11]$ & 8.23 $[5,11]$\\
\quad At least one new pair & 11 & 8.68 $[6,12]$ & 10.33 $[8,13]$\\
\midrule
Any linked pair after exclusion & 15 & 9.97 $[6,14]$ & 13.10 $[10,16]$\\
\quad Complete turnover & 5 & 4.94 $[2,8]$ & 5.37 $[3,8]$\\
\quad At least one new pair & 8 & 5.72 $[3,8]$ & 6.83 $[4,9]$\\
\bottomrule
\end{tabularx}
\end{table}

The expectations in Table~\ref{tab:turnover} allow the number of linked pairs to change. Fixing \(L\) would settle whether any linked pair appeared later by construction. With only \(M\) fixed, both the number of transitions retaining the category and the number with complete turnover fall within the ranges in each panel.

\subsection{What the title links change}

The title file contributes 571,922 distinct posts, only five with multiple destinations. Pooling both files yields 7,207 actual starts and 1,202 with both destinations present in the next quarter. Pooling the files leaves unchanged the set of 644 candidates open at both dates with a full preceding quarter. Their two observed pairing indicators and the relevant multi-destination margins also agree. The difference for these candidates comes from the earlier links. Of 460 candidates with no recorded prior body link, 113 have a title link in that quarter.

With title links included, 21 of 297 linked candidates repeat against 7.84 expected. The others yield 14 of 347 against 14.63. After exclusion these counts are 12 of 203 against 7.40 and 14 of 219 against 14.25. We compute expected counts by summing \(p_i q_i\) in each new class. For the two title-inclusive rows of Table~\ref{tab:gaps} we use 19,999 uniform joint reassignments (seed 734209). We fix the most frequent column's rows by row symmetry, shuffle the remaining row slots and reject assignments duplicating a name within a post. Every admissible table has the same multiplicity. As before, adjacent comparisons reuse a quarter's assignment.

\begin{table}[!htbp]
\centering
\caption{\textbf{Repeat rates with both quarters redrawn.} Differences are percentage points for candidates with a prior link minus those without. The first five rows use body links. Common source-quarters contain both classes and receive equal weight. The last two rows add title links. Exclusion removes r/subredditdrama as a source.}
\label{tab:gaps}
\small
\begin{tabularx}{\linewidth}{@{}Xrrrr@{}}
\toprule
Candidates & Linked / other & Observed & Expected & 95\% range\\
\midrule
Full prior quarter & 184 / 460 & 4.57 & $-1.49$ & $[-3.91,1.20]$\\
Omitting r/subredditdrama & 122 / 300 & 2.86 & $-2.45$ & $[-6.03,1.40]$\\
Both previously sent links & 130 / 229 & 5.63 & $-1.46$ & $[-4.37,1.89]$\\
36 common source-quarters & 163 / 372 & 6.79 & $-0.86$ & $[-7.64,6.73]$\\
30 common after omission & 101 / 250 & 5.88 & $-1.02$ & $[-9.16,8.02]$\\
\midrule
Body and title & 297 / 347 & 3.04 & $-1.58$ & $[-3.89,0.87]$\\
Body and title after exclusion & 203 / 219 & $-0.48$ & $-2.86$ & $[-6.25,0.82]$\\
\bottomrule
\end{tabularx}
\end{table}

\FloatBarrier
\subsection{Other histories in the body file}

The 16 linked repeats involved 15 distinct pairs in ten forums. Twelve returned as the exact two-destination list. In every case more than a week separated the last initial two-place post from the first later joint post. None repeated both the complete destination set and the released text-property vector across quarters.

We examined other histories after viewing the repeats. With two complete earlier quarters, 16 of 217 connected candidates recurred against 5.23 expected, compared with 16 of 354 against 16.57. With all preceding complete quarters, the counts were 23 of 300 against 10.57 and 12 of 344 against 11.90. Using an earlier joint reference by a different source in the preceding quarter instead of a direct link yields 11 of 168 against 6.22 and 24 of 476 against 16.25. In the latter partition both groups exceed their expected counts. We also considered same-quarter and whole-archive classifications. Both lack the temporal ordering of the prior-link comparison.

The check for earlier joint references searches every body-link post, regardless of size. Limiting the exclusion to the focal forum leaves 160 connected candidates with 14 repeats against 3.67 expected, and 418 unconnected candidates with 15 against 14.61. With the exclusion extended to every source, the respective counts are eight of 97 against 2.65 and 13 of 351 against 11.63. After omitting r/subredditdrama as a source, just four connected repeats remain among 64 candidates against 2.50 expected. These checks hold the observed earlier history fixed for each comparison.

\section{Sensitivity to date, recurrence and list size}\label{app:checks}

Table~\ref{tab:checks} reports forward comparisons. An initial pair has separate uses when each name also occurs without the other somewhere in the initial quarter. An earliest eligible start uses the first qualifying two-destination quarter in the study, even if the pair appeared on a longer list earlier. Weighting each original two-destination post equally gives 1,066 cases with both destinations present again, of which 496 return against 473.92 expected.

\begin{table}[!htbp]
\centering
\caption{\textbf{Observed starts followed forward.} Differences in percentage points use the cases where both destinations reappear. Brackets give source-resampling intervals. Shifts use eleven starts to retain full follow-up windows.}
\label{tab:checks}
\small
\setlength{\tabcolsep}{3pt}
\begin{tabularx}{\linewidth}{@{}Xrrrrr@{}}
\toprule
Restriction & Starts & Both & Joint & Expected & Gap [95\% interval]\\
\midrule
Primary & 7,202 & 808 & 269 & 249.70 & $2.39\ [0.74,4.42]$\\
Earliest eligible start & 6,903 & 698 & 205 & 187.43 & $2.52\ [0.82,4.51]$\\
One two-place post for this pair & 6,942 & 708 & 194 & 176.32 & $2.50\ [0.76,4.53]$\\
Multiple such posts & 260 & 100 & 75 & 73.38 & $1.62\ [-1.04,4.60]$\\
Separate uses at start & 825 & 387 & 108 & 100.23 & $2.01\ [0.18,3.87]$\\
No such separate uses & 6,377 & 421 & 161 & 149.47 & $2.74\ [0.46,5.50]$\\
\midrule
First six starting quarters & 2,838 & 338 & 106 & 102.70 & $0.97\ [-0.81,3.40]$\\
Last six starting quarters & 4,364 & 470 & 163 & 147.00 & $3.40\ [1.55,5.39]$\\
Starts in Q1 or Q3 & 3,640 & 392 & 128 & 119.75 & $2.10\ [0.40,3.86]$\\
Starts in Q2 or Q4 & 3,562 & 416 & 141 & 129.95 & $2.66\ [0.32,5.45]$\\
Omitting r/subredditdrama & 6,926 & 760 & 257 & 245.88 & $1.46\ [0.56,2.43]$\\
\midrule
Collapse within quarter & 7,202 & 808 & 269 & 249.61 & $2.40\ [0.75,4.43]$\\
Drop exact carryovers & 7,202 & 806 & 267 & 248.41 & $2.31\ [0.69,4.33]$\\
First eleven starts & 6,522 & 719 & 222 & 204.99 & $2.37\ [0.72,4.41]$\\
One-month shift & 6,659 & 755 & 245 & 235.56 & $1.25\ [-0.34,2.75]$\\
Two-month shift & 6,761 & 795 & 286 & 275.40 & $1.33\ [-0.31,3.10]$\\
Skip one quarter & 6,522 & 595 & 176 & 162.38 & $2.29\ [0.10,4.76]$\\
\bottomrule
\end{tabularx}
\end{table}

Collapsing duplicates keeps one copy of each combination of destination set and released property-vector string per source-quarter. The carryover exclusion removes later posts matching an earlier set and vector, retaining the starting cases and rebuilding all later margins. Six returns included at least one matching post. Four of those pairs remained together in other posts. Edited copies may escape both checks.

With cells of width \(w\) days, a day \(d\) since quarter start falls in cell \(\lfloor(d-o)/w\rfloor\), for integer offset \(o=0,\ldots,w-1\). Edge cells are truncated. The 808 cases stay fixed. Across seven weekly origins, 21--26 cases from 10--15 sources are open, 251--257 are required and the expected count ranges from 259.39 to 264.07. For 14-day cells, 29--38 are open, 247--252 are required and the expectation ranges from 258.54 to 262.50.

As a size sensitivity we allow a start inside a list of three to five destinations, once per pair, source and quarter. Those lists yield 10,390 initial cases, 979 with both destinations present later. Of 382 returns, 282 are required and 100 occur among 196 open cases. We report the exact support calculation for this population. Cases can overlap the two-destination starts.

The prior-link comparison needs one earlier quarter as well as a complete follow-up. We therefore moved all three windows together and kept ten starts for each calendar origin (Table~\ref{tab:boundaries}). Each shift reconstructs the forum's lists and the prior links between the destinations. The rows need not contain the same pairs. They share much of the observation period.

\begin{table}[!htbp]
\centering
\caption{\textbf{Earlier links under different calendar boundaries.} Both quarters allow alternatives. Observed and expected counts refer to pairs appearing together at both dates.}
\label{tab:boundaries}
\small\renewcommand{\arraystretch}{1.12}
\begin{tabular*}{\linewidth}{@{\extracolsep{\fill}}lrrrrrr@{}}
\toprule
& \multicolumn{3}{c}{Prior link} & \multicolumn{3}{c}{No prior link}\\
\cmidrule(lr){2-4}\cmidrule(lr){5-7}
First month & Pairs & Observed & Expected & Pairs & Observed & Expected\\
\midrule
January & 165 & 16 & 3.82 & 385 & 12 & 11.53\\
February & 148 & 13 & 4.20 & 340 & 14 & 13.98\\
March & 154 & 14 & 3.89 & 397 & 15 & 14.64\\
\midrule
\multicolumn{7}{@{}l}{\emph{Omitting r/subredditdrama}}\\
January & 117 & 10 & 3.55 & 257 & 10 & 11.09\\
February & 102 & 11 & 3.93 & 260 & 12 & 13.73\\
March & 110 & 9 & 3.55 & 297 & 12 & 14.19\\
\bottomrule
\end{tabular*}
\end{table}

\FloatBarrier
\Needspace{32\baselineskip}
\section{How the forward question arose}\label{app:origin}

Earlier work in this archive counted repeated occurrences \emph{within} a quarter. For any unordered pair appearing in \(c\) posts, every post after the first contributes a repeat. With \(n_B\) occurrences of complete set \(B\) and \(d_p\) different complete sets containing pair \(p\), the count is
\[
  R=T+C,\quad T=\sum_B(n_B-1)\binom{|B|}{2},\qquad
  C=\sum_p\max(d_p-1,0).
\]
The first component counts complete-set copies in pair units. The second retains one copy per set and counts what remains. If a pair belongs to \(m>0\) distinct larger sets, those sets contribute \(m-1\) to \(C\), and a two-place set consisting of the pair adds one more. The quarterly total on 5,666 eligible two-to-five-destination posts was 1,287, of which 842 came from \(T\) and 445 from \(C\).

\begin{table}[!htbp]
\centering
\caption{\textbf{Earlier within-quarter counts.} Both comparisons keep the same posts and destination frequencies within seven-day cells. The last two columns subtract the means of 288 retained exchange states from observed counts.}
\label{tab:earlier}
\small\renewcommand{\arraystretch}{1.12}
\begin{tabularx}{\linewidth}{@{}Xrrr@{}}
\toprule
Component & Observed & Across sizes allowed & Same size only\\
\midrule
All repeats & 1,287 & $+271.54$ & $+21.12$\\
Complete sets & 842 & $+237.73$ & $+13.05$\\
\quad Two destinations & 495 & $+122.54$ & $+14.59$\\
\quad Three to five destinations & 347 & $+115.18$ & $-1.54$\\
Different sets & 445 & $+33.81$ & $+8.07$\\
\quad Two-place and larger sets & 161 & $+29.09$ & $+8.35$\\
\quad Among larger sets & 284 & $+4.72$ & $-0.28$\\
\bottomrule
\end{tabularx}
\end{table}

The earlier calculation retains 1,411 source-quarters with at least two eligible multi-destination posts and a valid exchange among posts of size one through five. Two target positions in different posts can swap, rejecting duplicate destinations and holding with probability one half. The seven-day cells start at the quarter boundary. Each of three chains retains 96 states after 60 proposals per edge for burn-in and ten per edge between draws. Complete-set repetition accounts for 87.55\% of the net difference with cross-size exchanges allowed and 61.80\% with exact size fixed. The number of source-quarters where \(R\) varies across draws falls from 417 to 63.

One frequently copied list can supply many within-quarter repeats. The forward design instead gives the starting pair one outcome in the next quarter, including when either destination vanishes.

\end{document}